\documentclass[12pt]{article}
\usepackage[adobe-utopia]{mathdesign}
\usepackage{amsmath,amsthm,tcolorbox}
\usepackage{natbib,setspace,secdot}
\usepackage{tikz,pgfplots}
\pgfplotsset{compat=1.14}

\makeatletter
\patchcmd{\env@cases}{1.2}{1}{}{}
\makeatother

\usepackage[T1]{fontenc}

\makeatletter

\newenvironment{stepproof}[1][\proofname]{\par
  \pushQED{\hspace{\fill}\(\vartriangleleft\)}%
  \normalfont \topsep6\p@\@plus6\p@\relax
  \trivlist
  \item[\hskip\labelsep
        \itshape
    #1\@addpunct{.}]\ignorespaces
}{%
  \popQED\endtrivlist\@endpefalse
}
\makeatother

\definecolor{verylightblue}{rgb}{0.85,0.92,1}
\definecolor{lightblue}{rgb}{0.7,0.8,1}
\definecolor{lightyellow}{rgb}{1,1,0.7}
\definecolor{mediumblue}{rgb}{0.4,0.6,1}
\definecolor{lightred}{rgb}{1,0.8,0.8}
\definecolor{mediumred}{rgb}{1,0.6,0.6}
\definecolor{verylightred}{rgb}{1,0.9,0.9}
\definecolor{lightgreen}{rgb}{0.8,1,0.8}
\definecolor{darkgreen}{rgb}{0.2,1,0.2}
\definecolor{lightorange}{rgb}{1,0.7,0.45}
\definecolor{purple}{rgb}{0.8,0,0.8}
\definecolor{darkpurple}{rgb}{0.5,0,0.5}
\definecolor{darkredpurple}{rgb}{0.7,0,0.8}
\definecolor{lightyellowpurple}{rgb}{0.8,0.5,0.8}

\definecolor{LightYellowOrange}{cmyk}{0, 0.2, 0.8, 0}
\definecolor{LightOrange}{cmyk}{0, 0.3, 0.43, 0}

\definecolor{TELinkColor}{rgb}{0, 0, 0.6}%
\usepackage[pagebackref,colorlinks,urlcolor=blue,citecolor=TELinkColor,%
  linkcolor=TELinkColor,plainpages=false,breaklinks,%
  bookmarksnumbered,bookmarksopen=true,bookmarksopenlevel=0,%
  hyperfootnotes=true]{hyperref}
\usepackage{tebakref,hypcap}

\makeatletter

\newenvironment{pdescription}
               {\list{}{\labelwidth\z@ \itemindent\parindent
                         \advance\itemindent by-\leftmargin%
                        }}
               {\endlist}

\makeatother

\theoremstyle{definition}
\newtheorem{remark}{Remark}

\newif\ifdraft
\draftfalse

\usepackage{graphicx}

\newtheorem{lemma}{Lemma}
\newtheorem{proposition}{Proposition}

\newtheorem{step}{Step}

\theoremstyle{definition}

\sectiondot{section} 

\def\smallfrac#1#2{\text{\raisebox{1pt}{\(\scriptstyle\frac{#1}{#2}\)}}}

\newcommand{\OUT}{\textsc{out}}

\title{Non-median outcomes in  the subgame perfect equilibria of a model of sequential electoral competition: counterexamples to a conjecture\thanks{Prompted by Correa, Astra 6 (OpenAI) and Fable 5.1 (Anthropic) provided stunningly capable research assistance.  If they were human, they would certainly qualify for coauthorship.  For the four-player game, Astra 6 found the example we present. For the five-player game, it found an example and then Fable 5.1 found the simpler one that we present. We used a first draft written by Fable 5.1 as a starting point for the paper (and found that its expositional skills pale in comparison with its analytical skills). The paper is licensed under the \href{https://creativecommons.org/
licenses/by-nc-nd/4.0/}{Creative Commons Attribution-NonCommercial-NoDerivs
license (BY-NC-ND 4.0)}.}}
\author{Jos\'e Correa\\ \small Universidad de Chile
\and Martin J. Osborne\\ \small University of Toronto}
\date{2026.12.3}

\begin{document}

\maketitle\begin{abstract}
\noindent
In the mid-1980s, Osborne conjectured that in every subgame perfect equilibrium of  an extensive game that  models  sequential entry into a one-dimensional electoral competition, only the first and the last players enter, both at the median of the  distribution of the voters' favorite positions. We provide an example with four players that shows that the conjecture is false, and an example with five players that shows that the weaker conjecture that the game has such a subgame perfect equilibrium is also false.\end{abstract}

\section{Introduction}

In the framework inspired by Hotelling's brief discussion of electoral competition \citep[54]{Hotelling1929EJ}, candidates choose positions on a line, each citizen votes for the candidate whose position is closest to her favorite position, and the candidate with the most votes wins. For two candidates, the strategic game in which the players are the candidates has a unique Nash equilibrium, in which both candidates select the median of the citizens' favorite positions. 
The two-player extensive game in which the players decide sequentially whether to become candidates and if so at what position has a unique subgame perfect equilibrium with the same outcome. For more than two players, the strategic game generally has no (pure strategy)\ Nash equilibrium \citep[Section~10.1]{Osborne2025}, but for three players the extensive game has a unique subgame perfect equilibrium outcome,  and in this outcome the first and last players enter and select the median of the citizens' favorite positions and the second player chooses not to enter.

Following joint work with Amoz Kats in the mid-1980s, Osborne conjectured that these results for the extensive game extend to any number of players: the sequential game has a unique subgame perfect equilibrium outcome, and in this outcome the first and last players enter and choose the median of the citizens' favorite positions and the remaining players do not enter \citep{Osborne2025web}.
\citet{Osborne2026} proves a version of this conjecture for a variant of the game in which ties between candidates at distinct positions cannot occur. For the original game, in which ties are possible, we show that the conjecture is false.  We provide  a counterexample with four players, and also a  counterexample with five players  to the weaker conjecture that  omits the requirement of uniqueness.

 The only earlier attempts to construct a counterexample of which we are aware are those of   \citet{deVries2015} and \citet{Dagaev2026}.  In both cases, the distribution of the voters' favorite positions is uniform (on \([0,1]\)).  (In all our examples, it is nonuniform.)  De~Vries  proposes a twelve-player example, but his arguments are incomplete. Dagaev, whose work was independent and simultaneous with ours, argues that the subgame following the first two players' choosing the positions \(0.5\) and \(0.1\) (as in de~Vries's example) has a subgame perfect equilibrium in which the second player ties for first place  (\citealt[Proposition~9.1]{Dagaev2026}).\footnote{Dagaev provides  Lean code to check his results, in addition to standard  arguments.} As a consequence, the subgame following the first player's choosing \(0.5\) has a subgame perfect equilibrium in which the second player ties for first place. Thus the whole game either has  a subgame perfect equilibrium in which the first player chooses \(0.5\) and the second player enters,          or has  a subgame perfect equilibrium in which the first player chooses an action different from  the position \(0.5\) (possibly \OUT), 
  contrary to the claim of the conjecture that the outcome in which the first and last players enter at the median and the remaining players stay out is the unique subgame perfect equilibrium outcome. (Dagaev's result leaves open the question of whether  the game has a subgame perfect equilibrium with this outcome.)

\section{Model}
We study an extensive game with perfect information in which the set of players is \(\{1,\dots,n\}\) for some positive integer \(n\).  Let \(X=[\underline{x},\overline{x}]\), a compact interval of real numbers; \(X\) is the set of possible  \textit{positions} for the players. The players move sequentially.  Each player chooses either a position (point in \(X\)) or stays out (\OUT); every player observes all earlier choices. A player who chooses a position is a \emph{candidate}.
In the background there is a continuum of voters. Each voter has a favorite position; the fraction of voters whose favorite position is at most $x$ is $F(x)$, where $F$ is a distribution function. We assume throughout that
\begin{quote}
\(F\) is nonatomic, its support is an interval that is a subset of \(X\), and it has a density.
\end{quote}
Each voter endorses a candidate whose position is nearest to her favorite position; if several candidates occupy the same position, the votes for that position are divided equally among them. Precisely,  if the occupied positions are $y_1<\dots<y_k$ and, for \(j=1,\dots,k\), $n_j$ candidates occupy $y_j$, then the fraction of the votes received by each candidate at $y_j$ is
\[
\frac{F(z_j)-F(z_{j-1})}{n_j}
\qquad \text{where } z_0=\underline{x},\quad z_j=\frac{y_j+y_{j+1}}{2}\ \ (1\le j\leq k-1),\quad z_k=\overline{x}.
\]
  A player who stays out gets payoff~$0$. The candidates with the largest fraction of votes \emph{win}: if there are $r$ of them, each gets payoff $1/r$. Every other candidate \emph{loses} and gets payoff $-1$.
Denote this extensive game by \(\Gamma(F,n).\)

Every  game \(\Gamma(F,n)\) has a subgame perfect equilibrium (see, for example,  Proposition~10.2 of \citealt{Osborne2025}).
\begin{proposition}\label{p:spe-exists}
For any distribution \(F\) and any positive integer \(n\), the game \(\Gamma(F,n)\) has a subgame perfect equilibrium.
\end{proposition}

Under our assumptions, every function \(F\) has a unique \textit{median}: a position  \(m\) such that \(F(m)= \smallfrac{1}{2}\).
The following result characterizes the subgame perfect equilibrium outcomes of the games with two and three players (see, for example, Propositions~10.3 and 10.4 of \citealt{Osborne2025}).
\begin{proposition}\label{p:2and3players}
The outcome of every subgame perfect equilibrium of the game \(\Gamma(F,2)\) is that  each player chooses the median of \(F\), and the outcome of every  subgame perfect equilibrium of
the game \(\Gamma(F,3)\) is that players~\(1\) and \(3\) choose  the median  and  player~\(2\) chooses \(\OUT\).
\end{proposition}

\section{Four players}
\subsection{Positive result}
  
\begin{proposition}\label{p:4players}
 For every distribution function \(F\) satisfying our assumptions, the game \(\Gamma(F,4)\) has a subgame perfect equilibrium with the outcome     $(m,\OUT,\OUT,m)$, where \(m\) is the median of \(F\).\end{proposition}
\begin{proof}
Consider the subgame following player~\(1\)'s choice of \(m\).  We argue that if player~\(2\) enters, then in every subgame perfect equilibrium of the subsequent subgame she loses.

Denote the position that player~\(2\) chooses by \(b\), and assume that \(b\leq m\) (the case \(b\geq m\) is symmetric).

\begin{pdescription}
\item[\(b=m\).] If player 3 enters at any  \(c\leq m\),  player 4 can enter at \(m+\varepsilon\) for any small enough \(\varepsilon>0\) and win outright, causing player 3 to lose. Similarly, if player~\(3\) enters at any \(c>m\), player~\(4\) can enter at \(m-\varepsilon\) for any small enough \(\varepsilon>0\) and win outright, causing player~\(3\) to lose.  Thus in every subgame perfect equilibrium of the subgame following the entry of player~\(2\) at \(m\),  player~\(3\) stays out, and hence player~\(4\) enters close enough to \(m\) to win, causing player~\(2\) to lose. 
\item[$b<m$ with $F(\smallfrac{1}{2}(b+m))\ge \smallfrac{1}{3}$.] Suppose, contrary to our claim, that player~2 wins. If player~\(3\) stays out or enters at a position of at most \(m\),  player~\(4\) can enter at a position slightly greater than \(m\) and win outright, so that player~\(2\) loses.  Thus  player~\(3\) enters at a position, say \(c\), that exceeds \(m\) and therefore wins.  Also, by the following argument player~\(4\) stays out.  If player~\(4\)  enters, then players~\(2\), \(3\), and \(4\)  all win, and their common vote share is less than \(\smallfrac{1}{3}\) because regardless of where they enter, player~\(1\)'s vote share is positive.
 However, if player~\(4\)'s position is less than \(m\) then she and player~\(2\) share less than half of the votes, so that  their common vote share is less than \(\smallfrac{1}{4}\), and if her position is at least \(m\) then player~\(2\)'s vote share is  $F(\smallfrac{1}{2}(b+m))\ge \smallfrac{1}{3}$ 

Thus in any equilibrium in which player~\(2\) wins, player~\(3\) enters at a position greater than \(m\) and player~\(4\) stays out.  Given that players~\(2\) and \(3\) both win, player~\(3\)'s vote share is \(F(\smallfrac{1}{2}(b+m))\).  Denote the position that generates this share by \(c\).  (It is unique because the support of  \(F\) is an interval.)  If player~\(3\) deviates to a position slightly closer to \(m\), her vote share increases slightly (again because the support of \(F\) is an interval), that of player~\(1\) decreases slightly, and that of player~\(2\) remains the same. Thus player~\(4\) still optimally stays out, and hence player~\(3\) wins outright, contradicting our hypothesis that player~\(2\) wins.

\item[$b<m$ with $F(\smallfrac{1}{2}(b+m))< \smallfrac{1}{3}$.]
Given that her vote share is less than \(\smallfrac{1}{3}\), player~\(2\) can win only if four players enter, so that players~\(3\) and \(4\) must both enter and therefore win,  and hence the common vote share of players~\(2\), \(3\), and \(4\) is at least
\(\smallfrac{1}{4}\). If player~\(3\) or player~\(4\) enters at a position \(x<m\), then
the total vote share of her and player~\(2\) is less than \(\smallfrac{1}{2}\). Thus
players~\(3\) and \(4\) both enter at positions of at least \(m\). If these positions
both exceed \(m\), the total vote share of players~\(3\) and \(4\) is less than
\(\smallfrac{1}{2}\), so at least one of them enters at \(m\). If player 3 does so, then player 4 can enter at a
position slightly greater than \(m\) and win outright, so player 4 must enter at \(m\). If both of them
enter at \(m\), then player 4 can deviate to a slightly greater position and win outright. So player~\(3\) enters at a position \(c>m\).
Player~\(1\) then ties with player~\(4\), so all four players obtain  \(\smallfrac{1}{4}\).
Now suppose that  player~\(3\)  deviates to the position \(c'\in(m,c)\) for which
\(1-F(\smallfrac{1}{2}(m+c'))=\smallfrac{3}{8}\). We argue that player~\(4\) then optimally stays out, so that player~\(3\)  ties with
player~\(1\) alone, each of them obtaining  the vote share \(\smallfrac{3}{8}\), and thus the deviation increases player~\(3\)'s payoff. If player~\(4\) enters  at a position greater than \(c'\) she obtains less
than \(\smallfrac{3}{8}\), the vote share of player~\(1\). At \(m\)  or  \(c'\) she obtains half of \(\smallfrac{3}{8}\), while player~\(1\) or player~\(3\) continues to obtain \(\smallfrac{3}{8}\). At a position between \(m\) and \(c'\) her votes share is less than it would be if player~\(3\) were at \(c\), and player~\(1\)'s share is the same, so if she benefits from deviating to such a position she  benefits from deviating to the same position when player~\(3\)'s position is \(c\).     
At a position less than \(m\) her vote share does not depend on the position of
player~\(3\). If it is at least \(\smallfrac{3}{8}\), she would win there also
when player~\(3\)'s position is  \(c\), and \(m\) would not be her best action in that case. So it is
less than \(\smallfrac{3}{8}\), and she loses to player~\(3\).

\end{pdescription}
Thus in any subgame perfect equilibrium of the subgame of \(\Gamma(F,4)\) following player~\(1\)'s entry at \(m\), player~\(2\) loses if she enters, and so stays out.  Hence by \autoref{p:2and3players} for  \(\Gamma(F,3)\),  player~\(3\)  stays out and player~\(4\) enters at \(m\). The action profile   $(m,\OUT,\OUT,m)$ yields player~\(1\) the payoff~\(\smallfrac{1}{2}\), and the game \(\Gamma(F,4)\)  has no subgame perfect equilibrium in which player~\(1\) obtains a higher payoff (because wherever she enters, if players~\(2\) and \(3\) stay out, player~\(4\) can enter and at least tie for first place).  Thus    $(m,\OUT,\OUT,m)$  is a subgame perfect equilibri      um outcome of~\(\Gamma(F,4)\).   
\end{proof}

\begin{remark}
The assumption that the support of \(F\) is an interval is essential to this result. If \(X=[0,7]\) and the density of \(F\) is \(\frac{1}{6}\) on \([0,4]\) and \([5,7]\), and \(0\) elsewhere, \(\Gamma(F,4)\) has no subgame perfect equilibrium in which player~\(1\) enters at \(m\) (\(=3\)) and player~\(2\) stays out, because if, following player~\(1\)'s entry at \(m\), player~\(2\) enters at \(1\), then the following subgame has a subgame perfect equilibrium in which player~\(3\) enters at \(5\) and player~\(4\) stays out. Thus \((m,\OUT,\OUT,m)\) is not a subgame perfect equilibrium outcome of \(\Gamma(F,4)\) for this distribution~\(F\).
\end{remark} 

\subsection{Counterexample}

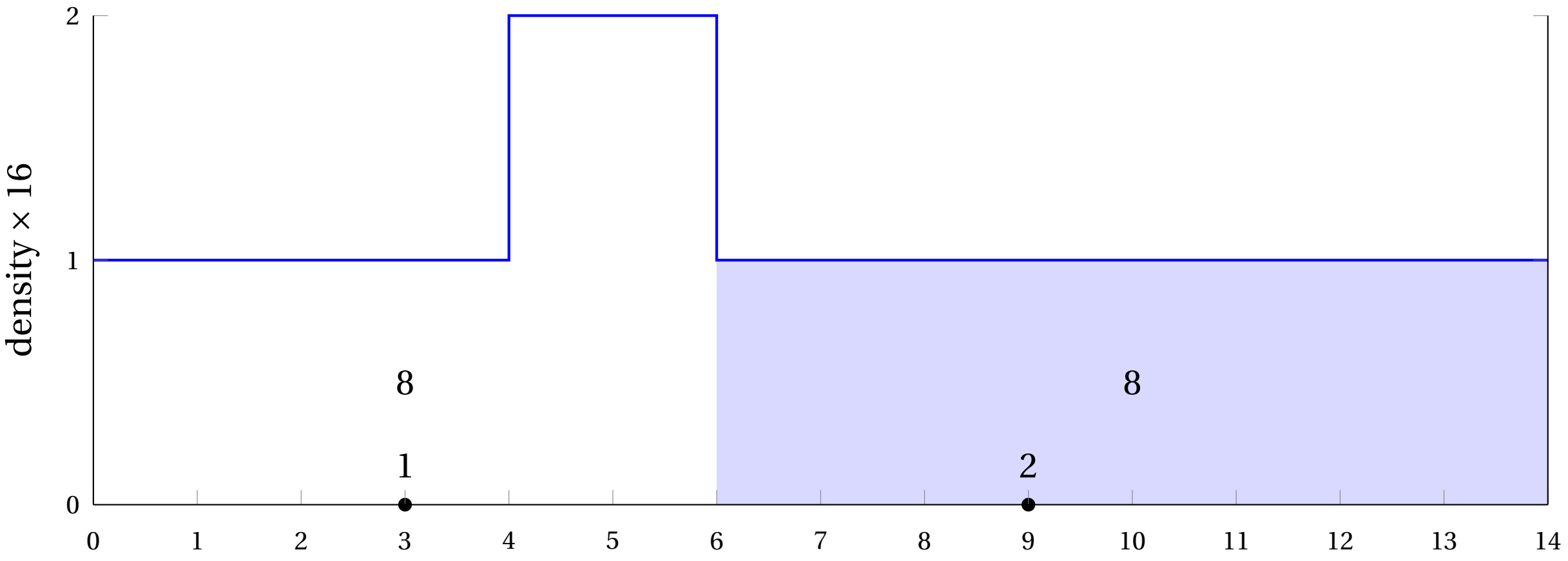
\begin{figure}[t]
\centering
\begin{tikzpicture}
\begin{axis}[width=\textwidth,height=0.4\textwidth,
  xmin=0,xmax=14,ymin=0,ymax=2,
  axis x line*=bottom,
  axis y line*=box,
  axis on top,
  clip=false,
  ylabel={density \(\times\) 16},
  xtick={0,1,...,14},ytick={0,1,2},
  x tick label style={yshift=-4pt},
  tick label style={font=\scriptsize},label style={font=\small}]
\fill[blue!15] (axis cs:6,0) -- (axis cs:6,1) -- (axis cs:14,1) -- (axis cs:14,0) -- cycle;
\addplot[thick,blue,const plot] coordinates
 {(0,1)(4,2)(6,1)(14,1)};
\node at (axis cs:3,0.5)  {\small $8$};
\node at (axis cs:10,0.5)   {\small $8$};
\foreach \x/\p in {3/1, 9/2} {
  \edef\temp{\noexpand\fill (axis cs:\x,0) circle (2pt);
    \noexpand\node[above=4pt] at (axis cs:\x,0) {\noexpand\small \p};}
  \temp
}
\end{axis}
\end{tikzpicture}
\caption{The density of the distribution~\(F\) for the (four-player) game in \autoref{p:example4}. }
\label{f:F4}
\end{figure}

We now present an  example of a game with four players that has a subgame perfect equilibrium in which the outcome is not \((m,\OUT,\OUT,m)\).
\begin{proposition}\label{p:example4}
The action profile   $(3,9,\OUT,\OUT)$ is the outcome of a subgame
perfect equilibrium of the game \(\Gamma(F,4)\) for the distribution \(F\) with the density given in \autoref{f:F4}.
\end{proposition}

For convenience, we  think of the distribution \(F\) as consisting of 16 votes rather than a  vote share of \(1\); the positions \(3\) and \(9\) for players~\(1\) and \(2\) result in each of those players receiving \(8\) votes (equivalent to vote shares of \(\smallfrac{1}{2}\)).  Arbitrary fractions of votes are of course possible.

\begin{lemma}\label{l:4-out}
In every subgame perfect equilibrium of the subgame following the entry of  players 1 and 2 at $3$ and $9$, players 3 and 4 stay out and hence players~\(1\) and \(2\) tie for first place.\end{lemma}

\begin{proof}
A single entrant
loses: outside $(3,9)$ she receives fewer than $5$ votes, and one of the
candidates at \(3\) and \(9\)  keeps $8$;  inside $(3,9)$ she also receives at most $5$ votes  and one of the other two candidates receives at least $6$.

Hence player 4 stays out if player 3 does, and player 3 can win only if
player 4 also enters, in which case both must win, and thus each must obtain at least a quarter of the
votes, which is $4$. Denote by \(c\) the position at which player~3 enters.
\begin{itemize}\setlength{\itemsep}{2pt}
\item $c<3$. She has fewer than $3$ votes.
\item $c=3$. Player 4  wins outright if she enters at $10$.\item $3<c<9$. For every optimal action of player 4, either player~\(3\) or player~\(4\) loses. If player~\(4\) enters  in
$(3,9)$, players~\(3\) and \(4\) together receive fewer than $8$
votes. If she enters at  $3$ or $9$ she receives fewer than $4$ votes (given  player 3's
entry in \((3,9)\)). If she enters in \([0,3)\) she
receives fewer than $3$ votes. If she enters in \((9,14]\) and ties with player 3, she can deviate to a slightly smaller position and win outright.
\item $c\ge9$. Player 4  wins outright if she enters at  $5$.\end{itemize}
Thus in every subgame perfect equilibrium of the subgame following the entry of  players 1 and 2 at $3$ and $9$, player~\(3\) stays out, and hence player~\(4\) also stays out.
\end{proof}

\begin{lemma}\label{l:4-alone}
In no subgame perfect equilibrium of the subgame following the entry of player 1  at $3$ does player 2 win outright.
\end{lemma}

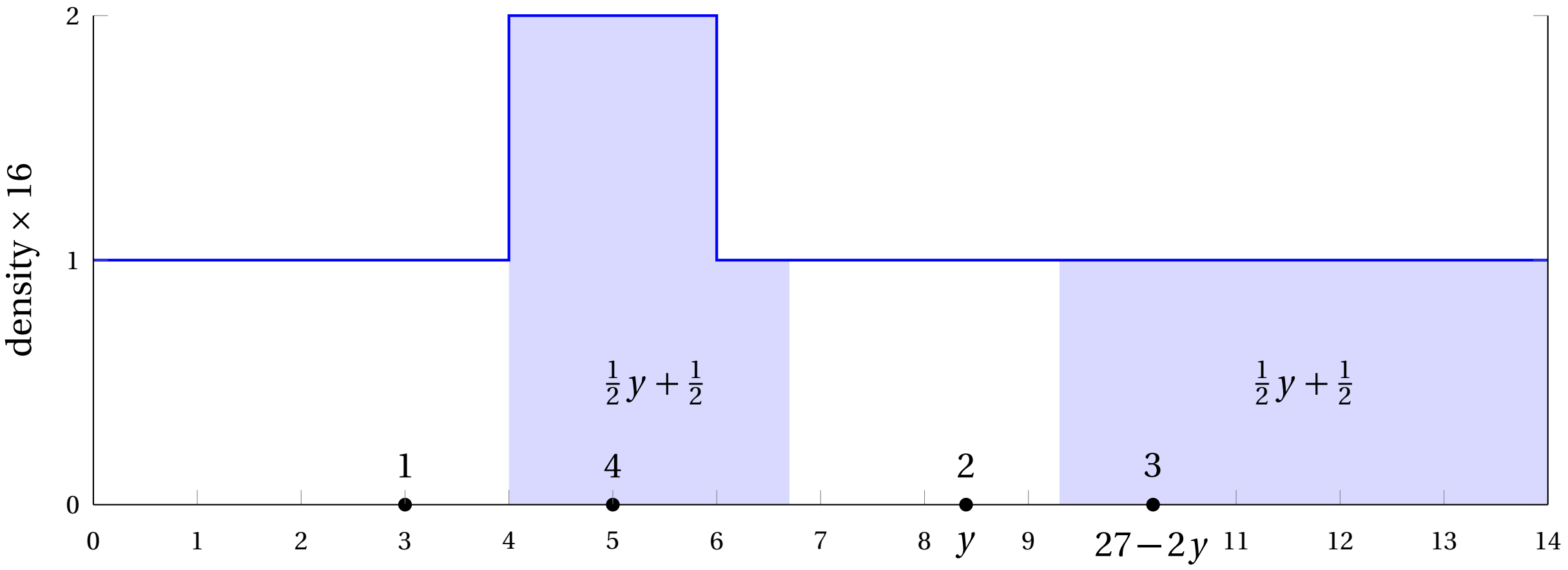
\begin{figure}[t]
\centering
\begin{tikzpicture}
\begin{axis}[width=\textwidth,height=0.4\textwidth,
  xmin=0,xmax=14,ymin=0,ymax=2,
  axis x line*=bottom,
  axis y line*=box,
  axis on top,
  clip=false,
  ylabel={density \(\times\) 16},
  xtick={0,1,...,9,11,12,...,14},ytick={0,1,2},
  x tick label style={yshift=-4pt},
  tick label style={font=\scriptsize},label style={font=\small}]
\fill[blue!15] (axis cs:4,0) -- (axis cs:4,2) -- (axis cs:6,2) -- (axis cs:6,1) -- (axis cs:6.7,1) -- (axis cs:6.7,0) -- cycle;
\fill[blue!15] (axis cs:9.3,0) -- (axis cs:9.3,1) -- (axis cs:14,1) -- (axis cs:14,0) -- cycle;
\addplot[thick,blue,const plot] coordinates
 {(0,1)(4,2)(6,1)(14,1)};
\node at (axis cs:5.4,0.5)  {\small $\frac{1}{2}y+\frac{1}{2}$};
\node at (axis cs:11.65,0.5)   {\small $\frac{1}{2}y+\frac{1}{2}$};
\foreach \x/\p/\q in {3/1/{}, 8.4/2/$y$, 10.2/3/$27-2y$, 5/4/{}} {
  \edef\temp{\noexpand\fill (axis cs:\x,0) circle (2pt);
    \noexpand\node[above=4pt] at (axis cs:\x,0) {\noexpand\small \p};
    \noexpand\node[below=4pt] at (axis cs:\x,0) {\noexpand\small \q};}
  \temp
}
\end{axis}
\end{tikzpicture}
\caption{For the four-player game in which the density of \(F\) is given in \autoref{f:F4}, if player~\(2\) enters at \(y\in[15/2,9)\) and player~\(3\) enters at \(27-2y\), an optimal action of player~\(4\) is \(5\), when she ties for first place with player~\(3\).}
\label{f:F4-L2}
\end{figure}

\begin{proof}
If the subgame has a subgame perfect equilibrium in which player~\(2\)  wins outright, then in this equilibrium  players 3
and 4  stay out and player~\(2\)'s position is in $(3,9)$. Denote this position $y$. We argue that in every subgame perfect equilibrium of the subgame following player~\(2\)'s choice of such a position, either  player 3 or player~4, or both, enter.

\begin{pdescription}
\item[ $y\in(3,15/2)$.] If player~\(3\) stays out, player 4  wins outright by entering at a position slightly greater than  $y$. 

\item[ $y\in (15/2,9)$.]  Suppose that  player 3 enters at $x=27-2y$, so that
$x\in(9,12)$.    Consider the actions of player 4.
\begin{itemize}\setlength{\itemsep}{2pt}
\item If she enters in \([0,3]\) she obtains fewer  than \(3\) votes and  player 3 obtains \(\smallfrac{1}{2}y+\smallfrac{1}{2}\in(17/4,5)\) votes, so that player~4 loses.
\item If she enters in  $(3,y)$ she receives at most $\smallfrac{1}{2}(y-3)+2=\smallfrac{1}{2}y+\smallfrac{1}{2}$ votes,
while player 3 receives \(14-\smallfrac{1}{2}(27-2y+y)=\smallfrac{1}{2}y+\smallfrac{1}{2}\), so that she either loses to player~3 or ties with her. She ties if she enters at \(5\), for example, as in \autoref{f:F4-L2}.
\item If she enters in \([y,14]\), she receives the most votes by entering at a position slightly greater than \(27-2y\) when this position is slightly greater than \(9\), in which case  she gets fewer than 5 votes and loses to player 1, who gets at least \(13/2\) votes.

\end{itemize}
So every optimal action of player~\(4\) results in a tie with player~\(3\) (and one such optimal action is \(5\)). Thus if player~\(3\)  enters at \(27-2y\), an optimal response by player~\(4\) results in players~\(3\) and \(4\) tying. Hence player~\(3\) enters (and wins) in every subgame perfect equilibrium of the subgame following player~\(2\)'s entry at \(y\in (15/2,9)\).  
\end{pdescription}
We conclude that for any position \(y\) of player~\(2\) in the subgame following the entry of player~\(1\) at \(3\), either player~\(3\) or player~\(4\), or both, enter. 
\end{proof}

\begin{proof}[Proof of \autoref{p:example4}]
 After player 1 chooses $3$, player 2 obtains \(\smallfrac{1}{2}\)
by choosing $9$ (Lemma~\ref{l:4-out}) and no more by choosing any other action
(Lemma~\ref{l:4-alone}). The game has no subgame perfect equilibrium in which player~\(1\) wins outright, so the action profile   $(3,9,\OUT,\OUT)$ is the outcome of a subgame
perfect equilibrium.\end{proof}

\section{Five players}

\subsection{Result}
\begin{figure}[t]
\centering
\begin{tikzpicture}
\begin{axis}[width=\textwidth,height=0.4\textwidth,
  xmin=0,xmax=20,ymin=0,ymax=2,
  axis x line*=bottom,
  axis y line*=box,
  axis on top,
  clip=false,
  ylabel={density \(\times\) 22},
  xtick={0,1,...,20},ytick={0,1,2},
  x tick label style={yshift=-4pt},
  tick label style={font=\scriptsize},label style={font=\small}]
\addplot[thick,blue,const plot] coordinates
 {(0,1)(8,2)(9,1)(11,2)(12,1)(20,1)};
\end{axis}
\end{tikzpicture}
\caption{The density of the distribution \(F\) for the (five-player)\ game in  \autoref{p:F5}.}
\label{f:F5}
\end{figure}
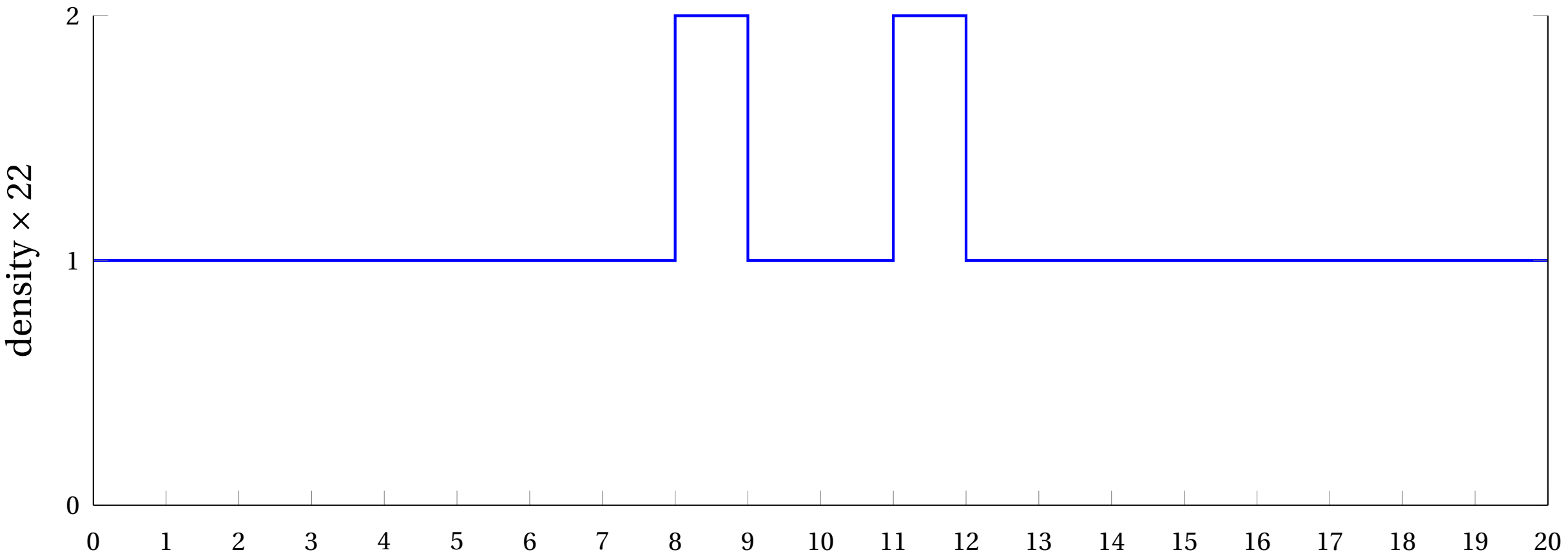

We now present an example of a game with five players for which no subgame perfect equilibrium has the outcome  \((m,\OUT,\OUT,\OUT,m)\).

\begin{proposition}\label{p:F5}
For the game   \(\Gamma(F,5)\) in which \(F\) is the distribution with the density given  in \autoref{f:F5}, in every subgame perfect equilibrium in which player~1 chooses the median, player~2 enters. \end{proposition}

Here is the idea. After players 1 and 2 have chosen $10$ and $2$, suppose that player 3  chooses $18$. Then players 4 and 5 can win only if they choose the positions  $8$ and $12$, in which case  the outcome is a  four-way tie among players 2, 3, 4, and 5 (and player~1 loses). Nothing else that player 3 can do gives her a payoff of more than \(\smallfrac{1}{4}\), because all the subgame perfect equilibria of the subgames following any of her other actions generate outcomes in which she either loses or ties with more than three other players. So in every subgame perfect equilibrium of the full game player 3's payoff is \(\smallfrac{1}{4}\), and it turns out that player 2 is one of the winners.

\subsection{Players 4 and 5 after \texorpdfstring{$(10,\,2,\,18)$}{(10, 2, 18)}}

If the five players select 10, 2, 18, 8, and 12 in that order, then players 2, 3, 4, and 5 tie for first place and player 1 loses (refer to \autoref{fig:playersPositions}).
In this section we consider the actions of players~\(4\) and \(5\) after  players 1, 2, and 3 choose 10, 2, and 18.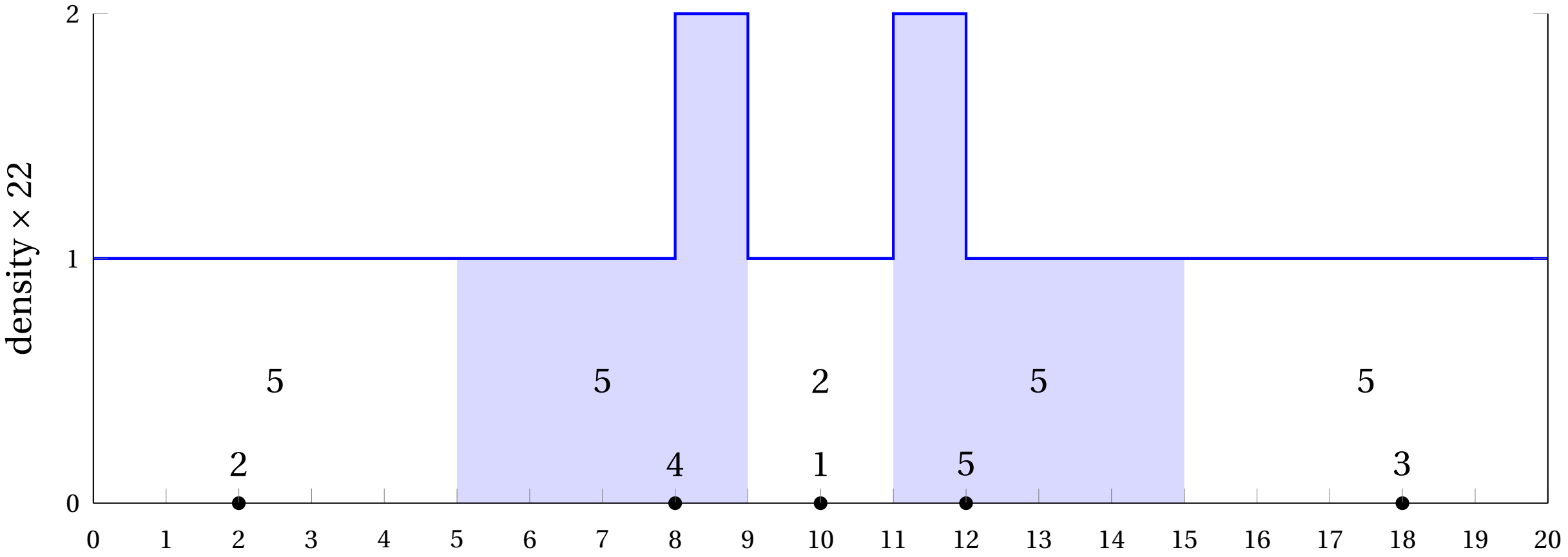
\begin{figure}[t]
\centering
\begin{tikzpicture}
\begin{axis}[width=\textwidth,height=0.4\textwidth,
  xmin=0,xmax=20,ymin=0,ymax=2,
  axis x line*=bottom,
  axis y line*=box,
  axis on top,
  clip=false,
  ylabel={density \(\times\) 22},
  xtick={0,1,...,20},ytick={0,1,2},
  x tick label style={yshift=-4pt},
  tick label style={font=\scriptsize},label style={font=\small}]
\fill[blue!15] (axis cs:5,0) -- (axis cs:5,1) -- (axis cs:8,1) -- (axis cs:8,2)
  -- (axis cs:9,2) -- (axis cs:9,0) -- cycle;
\fill[blue!15] (axis cs:11,0) -- (axis cs:11,2) -- (axis cs:12,2) -- (axis cs:12,1)
  -- (axis cs:15,1) -- (axis cs:15,0) -- cycle;
\addplot[thick,blue,const plot] coordinates
 {(0,1)(8,2)(9,1)(11,2)(12,1)(20,1)};
\node at (axis cs:2.5,0.5)  {\small $5$};
\node at (axis cs:7,0.5)    {\small $5$};
\node at (axis cs:10,0.5)   {\small $2$};
\node at (axis cs:13,0.5)   {\small $5$};
\node at (axis cs:17.5,0.5) {\small $5$};
\foreach \x/\p in {2/2, 8/4, 10/1, 12/5, 18/3} {
  \edef\temp{\noexpand\fill (axis cs:\x,0) circle (2pt);
    \noexpand\node[above=4pt] at (axis cs:\x,0) {\noexpand\small \p};}
  \temp
}
\end{axis}
\end{tikzpicture}
\caption{Positions for the players in our five-player example.}
\label{fig:playersPositions}
\end{figure}

\begin{lemma}\label{l:two}
In every subgame perfect equilibrium of the subgame following the history in which  players 1, 2, and 3  choose $10$, $2$, and $18$, players~\(4\) and \(5\) select the positions \(8\) and \(12\), players 2, 3, 4, and 5 tie for first place,  and player 1 loses.
\end{lemma}

\begin{proof}
We proceed in steps.
\begin{step}\label{step:l2-s1}
If player 4 chooses $8$, the best action for player 5 is $12$, and if player~4 chooses 12, the best action for player~5 is 8.
In both cases, players 2, 3, 4, and 5 tie for first place.\end{step}
\begin{stepproof}
 Suppose that player 4 chooses $8$.  For each possible position \(x\) of player~5, the outcome is given as follows.

\begin{pdescription}
\item[\(0\le x<12\):]  Outright win for player \(3\).\item[\(x=12\):] Tie between players 2, 3, 4, and 5; player~1 loses.
\item[\(12< x<16\):]  Tie between players \(2\) and \(4\); players 1, 3, and 5 lose.
\item[\(x=16\):] Tie between players 1, 2, and 4; players 3 and 5 lose,
\item[\(x>16\):] Outright win for player~1. 
\end{pdescription}

Thus the best position for player~\(5\) is 12.  
 A symmetric argument  shows that if player~4 chooses 12, the best action for player~5 is 8. 
\end{stepproof}

\begin{step}\label{step:l2-s2}
In no subgame perfect equilibrium of the subgame does player~4 enter and player~5 stay out.
\end{step}
\begin{stepproof}
For player~4 to enter, she must win.  Three other players enter, so player~4 must obtain at least  \(22/4\) votes, which exceeds 5.  But if player~\(5\) stays out, at every position for player~4 she obtains at  5 votes.  
\end{stepproof}

\begin{step}\label{step:l2-s3}
In any subgame perfect equilibrium of the subgame in which players~4 and 5 both enter, these players select the positions \(8\) and \(12\) and are in a four-way tie with players~2 and \(3\).
\end{step}
\begin{stepproof}
For players~4 and 5 to enter, they must both win.  Denote their common vote share by \(v\).  Then \(v\geq 22/5\), because players 4 and 5 can tie with at most three other players. Thus, the position of neither of them is in \([0,2]\) or \([18,20]\) (no position in those intervals has a vote share of more than \(3\)). Also, it is not \(10\), because a player choosing that position obtains at most 5 votes, and either player~2 or player~3 has a vote share of \(6\), so that the player choosing 10 loses. For the same reason, the positions of players~4 and 5 cannot both be in \((2,10)\) or  \((10,18)\).  Thus the position of one of them must be in \((2,10)\) and the position of the other must be in \((10,18)\). At any positions other than 8 and 12 either player~4 or player~5, or both, loses.  At these positions, players~2, 3, 4, and 5 are in a four-way tie.
\end{stepproof}

By \autoref{step:l2-s1}, if player~4 chooses  $8$ then the optimal action of player~5 is \(12\), and vice versa, resulting in a four-way tie. Steps~\ref{step:l2-s2} and \ref{step:l2-s3} show that no other position gives her more; staying out gives her $0$.
\end{proof}

\subsection{Player 3 after \((10,2)\)}

We now consider the subgame following the actions 10 and 2 by players 1 and 2.
We first establish two preliminary results.

\begin{lemma}\label{l:between2and10}
If, in the  subgame following the entry of player~1 at 10 and player~2 at 2,  two or more players select positions in \((2,10)\) then  at least one receives fewer than 4 votes.\end{lemma}

\begin{proof}
Denote the players' positions by \(x\) and \(y\).  If \(x=y\), then the players receive the same number of votes, equal to at most \(5/2\).  Now suppose that \(x<y\).  If \(\smallfrac{1}{2}(x+y)\leq 8\) then the candidate at \(x\) receives fewer than \(4\) votes.  If \(\smallfrac{1}{2}(x+y)> 8\) then the candidate at \(y\) receives fewer than 3 votes.\end{proof}

\begin{lemma}\label{l:same-number}
If, in the  subgame following the entry of player~1 at 10 and player~2 at 2,  a single player, say \(k\), selects a position  \(x\in (2,10)\) and  receives at least \(22/5\) votes and also at least the number of votes received by player~\(2\), then this player and player~\(2\) receive the same number of votes.\end{lemma}

\begin{proof}
Player~\(k\) receives 4 votes if \(2<x\leq 6\), \(1+\smallfrac{1}{2}x\) votes if \(6\leq x\leq8\), and 5 votes if \(8\leq x<10\), and player~\(2\) receives \(1+\smallfrac{1}{2}x\) votes for all \(x\in(2,10)\).
 Thus player~\(k\) receives at least as many votes as player~\(2\) if and only if \(x\leq 8\) and at least \(22/5\) votes if \(x\geq6.8\). For all \(x\in [6.8,8]\) the players receive the same number of votes, \(1+\smallfrac{1}{2}x\), so the result follows.
 \end{proof}
 
\sloppy
\begin{lemma}\label{l:bound}
Consider a subgame perfect equilibrium of the subgame following the entry of player~1 at 10,  player~2 at 2, and   player 3.
\begin{enumerate}
\item[(a)] If  both  player 4 and player~5 enter, player 3's payoff is at most~$\smallfrac{1}{4}$.
\item[(b)] If either player 4 or player~5 enters, but not both, then player 3 loses.
\end{enumerate}
\end{lemma}

\fussy
\begin{proof}
(a) If  players~\(4\) and ~\(5\) both enter and player~\(3\) wins,  then players 3, 4, and 5 all tie for first place (possibly with other players). If player 3's payoff exceeds $\smallfrac{1}{4}$ then at most three players tie for first place, so  those players are 3, 4, and 5, the common number of votes they receive, \(v\), exceeds   $ 22/5$, and players~1 and 2 both receive fewer than \(v\) votes.
Thus no player 3, 4, or 5 selects $2$, because if she did so player~2 would also tie for first place; similarly, none of these players selects  $10$. 
None of them selects a position less than  $2$, because then she would receive at most \(2\) votes.  At most one selects a position in  $(2,10)$, because if more did so then by \autoref{l:between2and10} at least one of them would receive  fewer than \(4<22/5\) votes.
Not all of them select a position greater than $10$, because then together they would need  at least $3\cdot 22/5>11$ votes and the total votes available for positions greater than 10 is $11$.
Hence one of them, say \(k\), selects a position   $x\in(2,10)$,  and the other two select positions greater than  $10$. But  by \autoref{l:same-number}, no such position~\(x\) yields  player~\(k\)  at least 22/5 votes and more votes than player~\(2\). 
Thus player~3's payoff is at most \(\smallfrac{1}{4}\).

(b) Suppose now that player 4 or player 5 enters, but not both, and that, contrary to the result, player 3 wins. Denote the player in \(\{4,5\}\) who enters by \(k\). There are four candidates, and hence at most four winners, so the common vote count \(v\) for players~3 and \(k\) is at least  $ 22/4$.
Thus neither of these players chooses a position of at most 2 or  in \((2,10)\), because the votes obtained by such a position  number at most \(5<22/4\).  If they both choose a position in \((10,20]\), they obtain less than \(11=2v\) votes in total, so it is not possible for  both of them to obtain \(v\) votes.
If they both choose  $10$, they share 16 votes with player~1, and  lose to player~\(2\), who gets 6 votes.
 If one of them chooses 10 and the other chooses a position in \((10,20]\), player~\(2\) obtains \(6\) votes, so $v\ge 6$; but then the two candidates at $10$, the one in \((10,20]\), and the one at $2$ would obtain at least $4\cdot 6>22$ votes.
Thus in any equilibrium in which player~4 or player~5 enters, but not both, player~\(3\) loses.
\end{proof}

\sloppy
\begin{lemma}\label{l:alone}
Consider a subgame perfect equilibrium of the subgame following the entry of player~1 at 10, player~2 at 2, and player 3  at some position $b$ in which players 4 and 5 stay out. Then player 3 wins if and only if $b\in[10, 14]$.
\end{lemma}

\fussy
\begin{proof}
If \(b<10\) or \(b>14\), player~\(1\) wins outright;
if $b=10$ or \(b=14\), players 1 and \(3\) tie for first place and player~\(2\) loses; and if \(10<b<14\), player~\(3\)
wins outright.
\end{proof}

\begin{lemma}\label{l:punish}
In every subgame perfect equilibrium of the subgame following the entry of player~1 at 10, player~2 at 2, and player 3  at any position $b\in[10,14]$, player 3 loses.
\end{lemma}

\begin{proof}
\textit{First suppose that} $10\le b\le 12$. We show that player~4 can enter at $14$ and win outright, given  player 5's optimal response, so that in every subgame perfect equilibrium of the subgame player~4 wins outright and thus player~\(3\) loses. 

If player~\(5\) stays out, player~\(4\) obtains at least \(7\) votes,  players~1 obtains at most 6, player~\(2\) obtains \(6\), and player~3 obtains at most 4 (attained if \(b=10\)), so player~\(4\) wins outright.

Now suppose that player~\(5\) enters, say at \(y\).  If  \(y\in [0,b]\), player~\(4\) wins outright by the argument for the case in which player~\(5\) stays out.  
If \(y\in(b,20]\), player~\(5\) obtains fewer votes than player~\(2\).
 So if player 5 enters, she loses.  

Thus player~\(5\)  stays out, and player 4 wins outright (and hence player~\(3\) loses).

\textit{Now suppose that} $12<b\le 14$. Let $c=30-b$, so that $16\le c<18$. We show that if player 4 enters at $c$,  then player 5 optimally enters at $8$.
For this configuration of positions, players 2, 4, and 5 obtain  \(5\) votes, and players 1 and 3 obtain fewer than 5, so that players 2, 4, and 5 win and players~\(1\) and \(3\) lose.

 Suppose that player~\(5\) enters and denote the position at which she does so  by \(y\).
If \(y\in [0,8)\), she obtains fewer votes than player~\(4\) (who obtains \(5\)).  If \(y\in (8,20]\), she obtains fewer votes than player~\(2\) (who obtains more than \(5\)). So in all these cases she loses.   

Thus following player~\(4\)'s entry at \(c\), player~\(5\)'s only  optimal action is to  enter at \(8\), generating a three-way tie between players~\(2\), \(4\), and \(5\) (with player~\(3\) losing).
So if player~\(4\)  enters at \(c\), she obtains the payoff  \(\smallfrac{1}{3}\), and hence in any subgame perfect equilibrium of the subgame following the entry of player~1 at 10, player~2 at 2, and player 3  at any position $b\in[10,14]$, her payoff is at least  \(\smallfrac{1}{3}\).  If in any such equilibrium player~\(3\)  won, then her payoff would equal that of player~\(4\) and thus exceed  \(\smallfrac{1}{4}\), contradicting \autoref{l:bound}.
Thus player~\(3\) loses.
\end{proof}

\subsection{Proof of \autoref{p:F5}}
\setcounter{step}{0}

\begin{step}
In any subgame perfect equilibrium of the subgame following the entry of player 1 at \(10\) and player~2 at \(2\), 
player 3's payoff is $\smallfrac{1}{4}$.
\end{step}
\begin{stepproof}
By \autoref{l:two}, choosing $18$ gives player~3 the payoff $\smallfrac{1}{4}$. If she enters and at least one of players 4 and 5 enters, her payoff is at most $\smallfrac{1}{4}$ by \autoref{l:bound}. If she enters and neither player~4 nor player~5 enters, she wins only if her position lies in $[10,14]$ (\autoref{l:alone}).  But, given the equilibrium choices of players~\(4\) and \(5\) in the subgame following her choice of such a position, she loses  (\autoref{l:punish}). Staying out gives her $0$. So every subgame perfect  equilibrium gives player 3 the payoff $\smallfrac{1}{4}$: she wins and ties with three other players.
\end{stepproof}

\begin{step}
In any subgame perfect equilibrium of the subgame following the entry of player 1 at \(10\) and player~2 at \(2\), both player 4 and player~5 enter, and hence both win.
\end{step}
\begin{stepproof}
If neither entered there would be three candidates and  hence at most three winners, contradicting the fact that player~\(3\)'s payoff is \(\smallfrac{1}{4}\). If exactly one entered, player 3 would lose by \autoref{l:bound}(b). So both enter, and hence both win.  
\end{stepproof}

Let $v$ be the number of votes received by players~3, 4, and 5. Given that player~\(3\)'s payoff is \(\smallfrac{1}{4}\), there are four winners, and they share at most $22$ votes,  so $v\le 22/4$.  Also $v\ge 22/5$ because the total number of votes is 22.

\begin{step}
In any subgame perfect equilibrium of the subgame following the entry of player 1 at \(10\) and player~2 at \(2\), exactly one of the players in the subgame chooses a position in  $(2,10)$ and ties with player 2.
\end{step}
\begin{stepproof}
No player in the subgame chooses a position in \([0,2]\), because such a position yields at most 3 votes.  At most one of them chooses a position  in $(2,10)$,  by \autoref{l:between2and10}.  At least one of them does so, otherwise player~\(2\) receives \(6>v\) votes.
So exactly one of them, say player~\(k\), does so.. Denote the position she chooses by  $x$. If \(x>8\), then player~\(k\) loses to player~\(2\).  Thus \(x\leq 8\).  Also, given \(v\geq 22/5\),  we have \(x\ge 6.8\).  For \(x\in[6,8]\), players~\(2\) and \(k\) tie.
\end{stepproof}

The result now follows: 
in every subgame perfect equilibrium of the subgame following player 1's choice of   $10$, player 2 gets $\smallfrac{1}{4}$ by choosing $2$. Staying out would give her $0$. Hence in every such equilibrium player 2 enters.
\qed

\subsection{Remarks}

\begin{remark}
 \autoref{p:F5} shows that the outcome described in the conjecture is not the outcome of any subgame perfect equilibrium. The result does not identify a subgame perfect equilibrium outcome. The outcome $(10,2,18,8,12)$ consists of \(10 \) followed by the outcome of a subgame perfect equilibrium of the subgame following player~\(1\)'s choice of \(10\).  In this outcome, player 1 loses, so it is not a subgame perfect equilibrium outcome of the whole game. Astra~6 says that the three subgame perfect equilibrium outcomes are \((\OUT, 10, \OUT, \OUT, 10)\),  \((2, 38/3, \OUT,\allowbreak \OUT, 38/3)\), and  \((18,  22/3, \OUT, \OUT, 22/3)\).  In the first case players 2 and 5 tie for first place, and in the second and third cases players~\(1\), \(2\), and \(5\) do so. The first and second cases are consistent because  the subgame following player~\(1\)'s choice of \(2\) has a subgame perfect equilibrium in which player~\(1\)  loses. 
\end{remark}

\begin{remark}
The proof relies on the non-uniformity of \(F\), and has no obvious implications for the outcome of a five-player game with a uniform distribution of the voters' favorite positions.
We do not know whether the conjecture is true for such a game.
\end{remark}

\begin{remark}
\autoref{p:F5}  asserts only that player~\(2\) enters in any subgame perfect equilibrium of the subgame following player~\(1\)'s choice of \(10\) (the median of \(F\)).  Fable 5.1 ran  an exhaustive backward induction over all positions on grids of mesh $1/500$ and $1/1000$ of $[0,1]$, in exact arithmetic, and found only $(18,8,12)$ and $(18,12,8)$ to be equilibrium outcomes of the subgame following \((10,2)\), with payoffs $(-1,\smallfrac{1}{4},\smallfrac{1}{4},\smallfrac{1}{4},\smallfrac{1}{4})$.
\end{remark}

\bibliographystyle{mjo}

\end{document}